\documentclass{ifacconf}

\usepackage{graphicx}      
\usepackage{natbib}        
\usepackage{color}
\definecolor{dkgreen}{rgb}{0,0.55,0} 
\definecolor{revclr}{rgb}{0.75,0,0.75} 

\usepackage{amsmath,mathrsfs}
\usepackage{amsfonts}
\usepackage{amssymb}
\usepackage{mathtools}
\mathtoolsset{showonlyrefs}
\usepackage{epstopdf}    
\usepackage{algorithm}
\usepackage{algorithmic} 

\usepackage{balance}
\usepackage{comment}
\usepackage{xfrac}
\usepackage{bm}
\usepackage{mathdots}
\usepackage{array}
\usepackage{physics}
\usepackage{float}
\usepackage{bbm}
\usepackage{etoolbox}

\newtheorem{corollary}{Corollary}[section]

\newtheorem{proposition}{Proposition}[section]

\DeclareMathAlphabet\mathbfcal{OMS}{cmsy}{b}{n}

\newcommand{\ExOneMC}{50}
\newcommand{\ExOneL}{20}
\newcommand{\ExOneMaxIter}{100}
\newcommand{\ExOneNmax}{10000}
\newcommand{\ExOneKfig}{20}
\newcommand{\ExOneTimeRUmax}{95.4}
\newcommand{\ExOneTimeNNmax}{1.36}
\newcommand{\ExOneSpeedNNsmallMax}{3.9}
\newcommand{\ExOneSpeedNNminHigh}{30}
\newcommand{\ExOneSpeedNNmax}{71}
\newcommand{\ExOneSpeedNNallMin}{30}
\newcommand{\ExOneSpeedNNproductMin}{158}
\newcommand{\ExOneSpeedNNproductMax}{188}
\newcommand{\ExOneSigmaMin}{252}
\newcommand{\ExOneSigmaMax}{272}
\newcommand{\ExOneEvalMinHigh}{318}
\newcommand{\ExOneEvalMaxHigh}{394}
\newcommand{\ExOneExactSmallHigh}{50}
\newcommand{\ExOneExactClustersHigh}{19}
\newcommand{\ExOneExactProductHigh}{0}
\newcommand{\ExOneUHighMax}{0.7}
\newcommand{\ExOneUProductHighMean}{4}
\newcommand{\ExOneUProductHighMax}{19}
\newcommand{\ExOneUGRminHigh}{1}
\newcommand{\ExOneUGRmaxHigh}{62}
\newcommand{\ExOneNisdHighMax}{4}
\newcommand{\ExOneNisdGRminHigh}{1.1}
\newcommand{\ExOneNisdGRmaxHigh}{2.0}
\newcommand{\ExOneNisdRUTwoFirst}{4.5\times 10^{-2}}
\newcommand{\ExOneNisdRUTwoLast}{2.2\times 10^{-3}}
\newcommand{\ExOneNisdRUHighLast}{0.30}

\begin{document}
\begin{frontmatter}

\title{Nearest-Neighbor Acceleration of Kullback-Leibler Gaussian Mixture Reduction\thanksref{footnoteinfo}}

\thanks[footnoteinfo]{This work was supported in part by the National Research and Development Agency (ANID) through Fondecyt grants 3240181 and 1261290, the Basal Project AFB240002 (AC3E), and Project FIUF 137139: Center for Sustainable Energy Transformation in Productive Sectors. Angel L. Cedeño also acknowledges support from E2TECH, Universidad de Santiago de Chile.}

\author[USACH]{Angel L. Cede\~no}
\author[UTFSM]{Daniel Gross}
\author[UTFSM]{Gonzalo Carvajal}
\author[UTFSM]{Juan C. Ag\"uero}
\author[TUe]{Rodrigo A. Gonz\'alez}

\address[USACH]{Electrical Engineering Department, University of Santiago of Chile, Santiago, Chile.}
\address[UTFSM]{Electronic Engineering Department, Universidad T\'ecnica Federico Santa Mar\'ia, Valpara\'iso, Chile, and Advanced Center for Electrical and Electronic Engineering, AC3E, Valpara\'iso, Chile.}
\address[TUe]{Department of Mechanical Engineering, Eindhoven University of Technology, Eindhoven, The Netherlands.}

\begin{abstract}
Gaussian sum filters and smoothers are used for the identification of systems whose state transition density and measurement likelihood are Gaussian mixtures. Since their number of mixture components multiplies at every time step, they rely on a reduction of the mixture, often by Runnalls' Kullback-Leibler (KL) algorithm. This algorithm evaluates the merge cost of every pair of components, however far apart, so its computation grows quadratically with the number of components. To address this limitation, we propose a modification of Runnalls' algorithm that restricts its merges to pairs of nearest neighbors. We bound the KL divergence of the reduction by the sum of the merge costs, characterize when the restricted algorithm returns the output of Runnalls' algorithm, and show that its number of cost evaluations grows only linearly, rather than quadratically, with the number of components. Experiments on synthetic mixtures with ten thousand components show that the restricted algorithm executes about 30 times faster than Runnalls' algorithm, with a similar error bound. For system identification, the proposed method lets Gaussian sum smoothers keep more components within the same computation time, and the bound quantifies the error of each reduction.
\end{abstract}


\end{frontmatter}

\section{Introduction}\label{sec:intro}
\vspace{-0.2cm}
Gaussian mixtures approximate any density in a broad class with arbitrary accuracy \citep{sorenson1971}, and are therefore widely used to represent non-Gaussian distributions in uncertainty propagation \citep{terejanu2008} and Bayesian inference \citep{west1993}. In system identification, Gaussian sum filters and smoothers handle quantized data \citep{cedeno2023mathematics}, jump Markov systems \citep{balenzuela2022parameter} and Wiener systems \citep{cedeno2025quadrature}, and provide the smoothed densities that the expectation-maximization (EM) algorithm needs to compute maximum likelihood estimates. Since products and convolutions of mixtures multiply the number of components, the mixture must be periodically replaced by one with far fewer components. This operation, Gaussian mixture reduction \citep{salmond1990}, must be accurate and fast, since it runs at every time step of a filter and, in identification, at every EM iteration.

Reduction methods are either greedy, merging at each step the pair of components with the smallest cost \citep{salmond1990,williams2003}, or clustering-based, partitioning the components into as many groups as the target order and replacing each group by a single Gaussian \citep{goldberger2005hierarchical}. The reduction error is naturally measured by the Kullback-Leibler (KL) divergence, which has no closed form between Gaussian mixtures \citep{hershey2007}. Among greedy methods, Runnalls' algorithm \citep{runnalls2007} uses as its cost a closed-form upper bound on the KL divergence caused by each merge. Unlike clustering methods, it needs no initialization or iterative optimization, offers a favorable balance between accuracy and cost for mixtures with a moderate number of components \citep{crouse2011look}, and is used in, e.g., parameter and simultaneous input and state estimation \citep{balenzuela2022parameter,gonzalez2025simultaneous}.

The drawback of Runnalls’ algorithm is that it evaluates the merge cost, which involves a determinant, for every pair of components, so its computation and memory grow quadratically with the number of components. For mixtures with thousands of components, such as products of forward and backward mixtures in smoothing, the reduction becomes the bottleneck of the estimation algorithm. Three strategies avoid the evaluation of all pairs. Pruning and threshold-based merging \citep{voma2006} discard components of small weight and merge nearby ones, but do not control the KL divergence. Clustering methods \citep{zhang2024gaussian} compare each component only with the current cluster centers, but iterate to a local optimum that depends on their initialization, often the output of a greedy method \citep{schieferdecker2009}. Finally, \citet{gaussianherding2025} reduce each block of a KD-tree partition independently, so components in different blocks are never merged and the error of the partition is not bounded. None of these strategies keeps the KL-driven merges of Runnalls' algorithm while removing their quadratic cost.

In this paper, we propose a computational enhancement of Runnalls’ algorithm by adapting the nearest-neighbor restriction used in agglomerative clustering \citep{franti2006fast}. The proposed algorithm merges only pairs of nearest neighbors, updates the candidates after each merge, and switches to the unrestricted algorithm once few components remain. We show that its memory and number of cost evaluations grow linearly with the number of components and, unlike the strategies above, it needs no thresholds, initialization or partition. We also show that the sum of the merge costs bounds the KL divergence of any reduction by merges, and we characterize when the proposed algorithm returns exactly the output of Runnalls’ algorithm, with a sufficient condition that explains why nearest neighbors make good candidates. In Monte Carlo experiments on synthetic mixtures with \ExOneNmax{} components, the proposed algorithm is at least \ExOneSpeedNNallMin{} times faster than Runnalls' algorithm, and more than \ExOneSpeedNNproductMin{} times faster on the products of forward and backward mixtures that arise in two-filter smoothing. Its bound stays within \ExOneUHighMax{}\% of that of Runnalls' algorithm on clustered mixtures and is \ExOneUProductHighMean{}\% larger on average on products.

\section{Background and Problem Formulation}
\label{sec:problem}

A Gaussian mixture $p$ of order $N$ over $\mathbb{R}^d$ is defined by the probability density function
\begin{equation}
	p(x) = \sum_{i=1}^{N} w_i \, \mathcal{N}(x; m_i, P_i),
	\quad w_i > 0, \quad \sum_{i=1}^{N} w_i = 1,
\end{equation}
where $\mathcal{N}(x; m, P)$ is the Gaussian density with mean $m$ and covariance $P \succ 0$. Gaussian mixture reduction seeks a mixture $q$ of order $K<N$ that approximates $p$. A natural choice of dissimilarity is the KL divergence
\begin{equation}\label{eq:kl}
	D_{\mathrm{KL}}(p \,\|\, q) := \int_{\mathbb{R}^d} p(x) \log \frac{p(x)}{q(x)} \, \textnormal{d}x.
\end{equation}
Since \eqref{eq:kl} has no closed form between Gaussian mixtures, it cannot be minimized directly over the mixtures of order $K$, and we rely instead on algorithms that reduce the order one merge at a time. Runnalls' algorithm \citep{runnalls2007} uses an upper bound on the KL divergence between the current mixture, initially $p$, and the mixture in which components $i$ and $j$ are merged, given by
\begin{equation}\label{eq:runnalls-cost}
		B(i,j) = \frac{1}{2}\big(w_{ij}\log\det P_{ij} - w_i\log\det P_i- w_j\log\det P_j \big),
\end{equation}
where $w_{ij}$ and $P_{ij}$ are the weight and covariance of the merged component. Once the pair $(i,j)$ that minimizes $B$ is chosen, the algorithm merges the two components into the weighted Gaussian with
\begin{align}
	w_{ij} &= w_i + w_j, \qquad
	m_{ij} = \beta_i m_i + \beta_j m_j, \label{eq:merge-mean}\\
	P_{ij} &= \beta_i P_i + \beta_j P_j + \beta_i \beta_j (m_i - m_j)(m_i - m_j)^{\!\top}, \label{eq:merge-cov}
\end{align}
where $\beta_i = w_i / w_{ij}$ and $\beta_j = w_j / w_{ij}$, and repeats until $K$ components remain. The merge described by \eqref{eq:merge-mean}--\eqref{eq:merge-cov} preserves the weight and the first two moments of the pair, and the merged Gaussian is the one closest to the normalized pair in the sense of \eqref{eq:kl} \citep[Sec.~III]{runnalls2007}. 

Any reduction by merges can be described in terms of the original components. Consider a reduction that ends with $K$ components, and let $I_k\subseteq\{1,\dots,N\}$ contain the indices of the original components that were merged into the $k$th of them. The sets $I_1,\dots,I_K$ then form a partition $\pi=\{I_1,\dots,I_K\}$ of $\{1,\dots,N\}$. For a nonempty set $I\subseteq\{1,\dots,N\}$, let $w_I=\sum_{i\in I}w_i$, $m_I=w_I^{-1}\sum_{i\in I}w_i m_i$ and
\begin{equation}\label{eq:cluster}
	P_I = \frac{1}{w_I}\sum_{i\in I} w_i\left[P_i + (m_i-m_I)(m_i-m_I)^{\top}\right].
\end{equation}
Induction over \eqref{eq:merge-mean}--\eqref{eq:merge-cov} shows that, whatever the order of the merges, the reduction returns
\begin{equation}\label{eq:qpi}
	q_\pi(x) = \sum_{k=1}^{K} w_{I_k}\, \mathcal{N}(x; m_{I_k}, P_{I_k}).
\end{equation}
Thus, algorithms that merge through \eqref{eq:merge-mean}--\eqref{eq:merge-cov}, such as Runnalls' algorithm, differ only in the partition they produce, and every intermediate mixture of the reduction has the form \eqref{eq:qpi} for the partition formed so far.

In Runnalls' algorithm, the cost $B(i,j)$ must be evaluated and stored for all $\binom{N}{2}=N(N-1)/2$ pairs before the first merge, which requires $O(N^2)$ operations and memory. Moreover, each entry requires the determinant of the $d\times d$ merged covariance in \eqref{eq:merge-cov}, computed via a Cholesky factorization at cost $O(d^3)$. Our goal is to retain the greedy selection of merges by \eqref{eq:runnalls-cost} while reducing the number of cost evaluations and the memory from quadratic to linear in $N$, and to compare the accuracy of the result with that of Runnalls' algorithm.

\section{KL Reduction with Restricted Merges}
\label{sec:method}
Section~\ref{sec:problem} showed that a reduction by merges is completely determined by the partition it produces, so an algorithm that forms the same sets as Runnalls' algorithm, in whatever order, returns the same mixture. By \eqref{eq:merge-cov}, the covariance of a merged component grows with the distance between the two means, so merging two components with substantial weights whose means are far apart relative to their covariances has a large cost \eqref{eq:runnalls-cost}. Thus, Runnalls' algorithm tends to merge nearby components, yet it evaluates the costs of all pairs. To mitigate this computational burden, divide-and-conquer reductions have been proposed for clustering the components into blocks and reducing each block separately \citep{gaussianherding2025}. However, a cut between two blocks separates nearby components, which Runnalls' algorithm may merge, and the number of merges in each block is fixed in advance rather than set by the merge costs. Inspired by the acceleration of agglomerative clustering by nearest-neighbor graphs \citep{franti2006fast}, we remove both drawbacks by restricting the merges to pairs of nearest neighbors, and complete the reduction with Runnalls' algorithm once few components remain.

We measure the proximity of two components by the Euclidean distance between their means. For an integer $L$ with $1\le L<N$, the $L$ nearest neighbors of component $i$ are the $L$ components $j\neq i$ with the smallest distances $\|m_j-m_i\|$. We define the set $E$ of candidate pairs as the set of all pairs $(i,j)$ in which $j$ is one of the $L$ nearest neighbors of $i$ or $i$ is one of those of $j$. This set has at most $NL$ pairs, and we call the components paired with $i$ in $E$ the candidates of $i$. The nearest neighbors of all components can be found with a KD-tree, a binary tree that splits the set of means recursively along one coordinate at a time, in $O(N\log N)$ expected operations for fixed $L$ and dimension $d$, with a constant that grows exponentially with $d$ \citep{friedman1977algorithm}.

The proposed algorithm, detailed in Algorithm~\ref{alg:hkl}, runs in two phases. The first phase is Runnalls' algorithm with the minimization of \eqref{eq:runnalls-cost} restricted to the pairs in $E$. After merging $i$ and $j$, it gathers the candidates of $i$ and of $j$ and keeps at most $L$ of them, those whose means are nearest to the mean of the merged component. It then replaces the pairs of $E$ that contain $i$ or $j$ by the pairs between the merged component and the kept candidates. The other components are unchanged, and so are the costs between them, so each merge requires only the costs of at most $L$ new pairs, instead of one for every remaining component in Runnalls' algorithm. The first phase stops when $S$ components remain or when $E$ is empty, and the second phase completes the reduction to $K$ components with Runnalls' algorithm. The switching order $S$, with $K\le S\le N$, therefore sets when the merges become unrestricted. With $S=N$, Algorithm~\ref{alg:hkl} is Runnalls' algorithm, and with $S=K$ the second phase runs only if $E$ becomes empty before $K$ components remain. 

\begin{algorithm}[t]
	\caption{KL reduction with restricted merges}\label{alg:hkl}
	\begin{algorithmic}
		\STATE \textbf{input} Gaussian mixture $\{w_i, m_i, P_i\}_{i=1}^N$, target order $K$, number of neighbors $L$, switching order $S$
		\STATE Form $E$ from the $L$ nearest neighbors of each component, and compute $B(i,j)$ for all $(i,j)\in E$
		\WHILE{more than $S$ components remain and $E\neq\emptyset$}
		\STATE Select the pair $(i,j)\in E$ with the smallest $B(i,j)$
		\STATE Replace components $i$ and $j$ by their merge \eqref{eq:merge-mean}--\eqref{eq:merge-cov}
		\STATE Replace the pairs of $E$ that contain $i$ or $j$ by pairs between the merged component and up to $L$ candidates of $i$ or $j$ whose means are nearest to its own, and compute their costs
		\ENDWHILE
		\STATE Reduce the remaining components to $K$ with Runnalls' algorithm
		\STATE \textbf{return} the reduced mixture
	\end{algorithmic}
\end{algorithm}

\section{Theoretical Analysis}
\label{sec:theory}
Algorithm~\ref{alg:hkl} replaces the evaluation of all pairs by a restriction of the merges, which raises two questions: how accurate its output is compared with that of Runnalls' algorithm, and how much computation it saves. Sections~\ref{subsec:accuracy} and~\ref{subsec:cost} answer them in that order.

\vspace{-0.2cm}
\subsection{Accuracy and equivalence with Runnalls' algorithm}
\label{subsec:accuracy}
\vspace{-0.2cm}
We measure the accuracy of Algorithm~\ref{alg:hkl} by the KL divergence \eqref{eq:kl} between $p$ and its output. The following result bounds this divergence, which has no closed form, by the sum of the merge costs. 

\begin{proposition}\label{prop:cert}
	For every partition $\pi=\{I_1,\dots,I_K\}$ of $\{1,\dots,N\}$,
	\begin{multline}\label{eq:U}
		D_{\mathrm{KL}}(p\,\|\,q_\pi) \le U(\pi) := \frac{1}{2}\sum_{k=1}^{K} w_{I_k}\log\det P_{I_k}\\
		- \frac{1}{2}\sum_{i=1}^N w_i\log\det P_i,
	\end{multline}
	where $U(\pi)$ is the sum of the costs of any sequence of merges that leads from $p$ to $q_\pi$.
\end{proposition}

\emph{Proof.} Since $w_{I_k}=\sum_{i\in I_k}w_i$, the mixture \eqref{eq:qpi} gives each component $i\in I_k$ of $p$ the weight $w_i$ and the Gaussian $\mathcal{N}(\cdot\,;m_{I_k},P_{I_k})$. The joint convexity of the KL divergence \citep[Thm.~2.7.2]{cover2006} therefore bounds $D_{\mathrm{KL}}(p\,\|\,q_\pi)$ by the sum over $k$ of
\begin{equation}
	\begin{aligned}
		&\sum_{i\in I_k} w_i\, D_{\mathrm{KL}}\big(\mathcal{N}(\cdot\,;m_i,P_i)\,\big\|\,\mathcal{N}(\cdot\,;m_{I_k},P_{I_k})\big)\\
		&\qquad= \frac{1}{2}\Big(w_{I_k}\log\det P_{I_k}-\sum_{i\in I_k}w_i\log\det P_i\Big).
	\end{aligned}
\end{equation}
The equality follows from the KL divergence between Gaussians: by \eqref{eq:cluster}, the weighted sum of $P_i+(m_i-m_{I_k})(m_i-m_{I_k})^{\top}$ over $i\in I_k$ equals $w_{I_k}P_{I_k}$, so the trace and quadratic terms cancel the dimension terms. Summing over $k$ gives the bound. Merging two components of $q_\pi$ replaces two terms of the first sum in \eqref{eq:U} by one, and the change is the cost \eqref{eq:runnalls-cost} of the merge. Summing these changes from the partition into singletons, for which $U$ vanishes, shows that $U(\pi)$ is the sum of the merge costs. $\hfill\square$

Proposition~\ref{prop:cert}  shows that Runnalls' algorithm is the greedy minimization of $U$ over partitions, since each of its steps adds the smallest possible cost to $U$, while the first phase of Algorithm~\ref{alg:hkl} performs the same minimization over the candidate pairs only. The two algorithms thus add the same costs as long as they perform the same merges. At the first merge where they differ, Algorithm~\ref{alg:hkl} adds a cost no smaller than that of Runnalls' algorithm, and the two runs then follow different paths, along which the order of their bounds can reverse, since both algorithms are greedy. 
Since both algorithms minimize the same increments of $U$, Algorithm~\ref{alg:hkl} over fewer pairs, they perform the same merges exactly when the pair of minimum cost among all pairs is a candidate at every step of the first phase, as the next result makes precise.

\begin{proposition}\label{prop:exact}
	Assume that the pair of minimum cost is unique at every step of Runnalls' algorithm, and let $E_{r}$ denote the candidate pairs that Algorithm~\ref{alg:hkl} holds after performing the first $r$ merges of Runnalls' algorithm, with $E_0=E$. Then, Algorithm~\ref{alg:hkl} performs the same merges as Runnalls' algorithm, in the same order, if and only if, for every $r\le N-S$ with $E_{r-1}\neq\emptyset$, the $r$th merge of Runnalls' algorithm joins a pair in $E_{r-1}$.
\end{proposition}

\emph{Proof.} Suppose that both algorithms have performed the same first $r-1$ merges, so that they hold the same mixture and Algorithm~\ref{alg:hkl} holds $E_{r-1}$. If $r\le N-S$ and $E_{r-1}\neq\emptyset$, Algorithm~\ref{alg:hkl} is in its first phase and merges the pair of minimum cost in $E_{r-1}$, while Runnalls' algorithm merges the unique pair of minimum cost among all pairs. These pairs coincide if and only if the latter lies in $E_{r-1}$. Otherwise, Algorithm~\ref{alg:hkl} is in its second phase, which applies Runnalls' algorithm to the same mixture and thus performs the same merge. Induction over $r$ gives the result. $\hfill\square$

The condition of Proposition~\ref{prop:exact} involves the merges of Runnalls' algorithm, so it cannot be checked without running that algorithm. The following corollary gives a quantitative sufficient condition for the equivalence of the two algorithms in terms of the mixture itself.

\begin{corollary}\label{cor:groups}
	Assume that the pair of minimum cost is unique at every step of Runnalls' algorithm, and that the components of $p$ form $M\le S$ groups of at most $L+1$ components, whose means have a diameter of at most $\delta$, and that the convex hulls of the means of different groups lie at a distance $D>\delta$. Let $\bar\lambda$ bound the eigenvalues of all $P_i$, let $\underline{w}=\min_i w_i$, and let $U_G$ be the bound \eqref{eq:U} for merging a group $G$ into one component. If
	\begin{equation}\label{eq:sepcond}
		\max_G U_G < \underline{w}\,\log\Big(1+\frac{D^2}{4(\bar\lambda+\delta^2)}\Big),
	\end{equation}
	then Algorithm~\ref{alg:hkl} performs the same merges as Runnalls' algorithm.
\end{corollary}

\emph{Proof.} By Proposition~\ref{prop:exact}, it suffices that each of the first $N-M\ge N-S$ merges of Runnalls' algorithm joins two components of the same group that form a candidate pair. Suppose that the first $r-1$ merges do so, so that every current component lies in one group, with its mean in the convex hull of the group. Since $D>\delta$, the $L$ nearest neighbors of a component include the at most $L$ other components of its group, and a merged component keeps them as candidates, so $E_{r-1}$ contains every pair within a group. A merge within a group $G$ costs at most $U_G$, since the merges that join $G$ into one component cost $U_G$ in total by Proposition~\ref{prop:cert}, and every cost is nonnegative, as it bounds a KL divergence. Now let $i$ and $j$ be current components of different groups, with $w_i\le w_j$, $\Delta=m_i-m_j$ and $\bar P=\beta_iP_i+\beta_jP_j$. By \eqref{eq:merge-cov}, $P_{ij}=\bar P+\beta_i\beta_j\Delta\Delta^{\top}$, so the matrix determinant lemma and the concavity of $\log\det$ on positive definite matrices give, in \eqref{eq:runnalls-cost},
\begin{equation}
	B(i,j)\ge\tfrac12\,w_{ij}\log\big(1+\beta_i\beta_j\,\Delta^{\top}\bar P^{-1}\Delta\big).
\end{equation}
Here $\beta_i\beta_j\ge w_i/(2w_{ij})$, and $\Delta^{\top}\bar P^{-1}\Delta\ge\kappa:=D^2/(\bar\lambda+\delta^2)$, since $\|\Delta\|\ge D$ and, by \eqref{eq:cluster}, no eigenvalue of $\bar P$ exceeds $\bar\lambda+\delta^2$. As $s\mapsto s\log(1+c/s)$ is nondecreasing for $c>0$, and $w_{ij}\ge 2w_i$, it follows that $B(i,j)\ge w_i\log(1+\kappa/4)\ge\underline{w}\log(1+\kappa/4)$, which exceeds $\max_G U_G$ by \eqref{eq:sepcond}. Hence the $r$th merge of Runnalls' algorithm joins two components of the same group, which form a pair in $E_{r-1}$. $\hfill\square$

By Corollary~\ref{cor:groups}, Algorithm~\ref{alg:hkl} returns the same mixture as Runnalls' algorithm when the components form groups of at most $L+1$ components that lie far apart relative to their spread and their weights. The condition is conservative, but it shows that the required separation grows as the smallest weight $\underline{w}$ decreases, so components of small weight are the main source of differences between the two outputs.

\vspace{-0.2cm}
\subsection{Computational cost analysis}
\label{subsec:cost}
\vspace{-0.2cm}
Since each evaluation of the cost \eqref{eq:runnalls-cost} requires the determinant of a merged covariance, we measure the computation of both algorithms by their numbers of cost evaluations, which Proposition~\ref{prop:cost} counts. 

\begin{proposition}[Cost evaluations]\label{prop:cost}
	Runnalls' algorithm evaluates the cost \eqref{eq:runnalls-cost}
	\begin{equation}
		\tfrac12 N(N-1)+\tfrac12(N-K)(N+K-3) = N^2-\tfrac12 K^2 + O(N)
	\end{equation}
	times and stores $O(N^2)$ costs. With $L$ nearest neighbors, the first phase of Algorithm~\ref{alg:hkl} evaluates at most $(2N-S)L$ costs and stores $O(NL)$. If the first phase leaves $S'>K$ components, the second phase evaluates at most $S'^2-\frac12 K^2+O(S')$ costs, and $S'=S$ unless $E$ becomes empty.
\end{proposition}

\emph{Proof.} After its $r$th merge, Runnalls' algorithm holds $N-r$ components and evaluates the costs between the merged component and the other $N-r-1$, which over $r=1,\dots,N-K$ adds $\frac12(N-K)(N+K-3)$ evaluations to the $\frac12N(N-1)$ of the initial table. In the first phase of Algorithm~\ref{alg:hkl}, every component has $L$ nearest neighbors, so $E$ has at most $NL$ pairs, and each merge evaluates at most $L$ costs because the merged component keeps at most $L$ candidates. The first phase performs at most $N-S$ merges, which gives at most $(2N-S)L$ evaluations in total. The second phase is Runnalls' algorithm on $S'$ components, so the first count applies with $N$ replaced by $S'$. $\hfill\square$

By Proposition~\ref{prop:cost}, for $S'=S$, the ratio between the cost evaluations of Runnalls' algorithm and those of Algorithm~\ref{alg:hkl} is, up to lower-order terms, at least
\begin{equation}\label{eq:speedup}
	\sigma = \frac{N^2-\frac12K^2}{(2N-S)L+S^2-\frac12K^2}.
\end{equation}
For fixed $K$, $S$ and $L$, $\sigma=N/(2L)+O(1)$, so $\sigma$ grows linearly with $N$. Algorithm~\ref{alg:hkl} also finds the nearest neighbors, which a KD-tree does in $O(N\log N)$ expected operations, and maintains a priority queue over $E$, which takes $O(NL\log N)$ operations. These operations require no factorization, and their number grows more slowly than the $N^2$ cost evaluations of Runnalls' algorithm, each of which costs $O(d^3)$ operations. The computation time of Runnalls' algorithm therefore exceeds that of Algorithm~\ref{alg:hkl} by a factor that grows almost linearly with $N$.

\section{Numerical Example}
\label{sec:examples}
We compare three methods in a Monte Carlo study on synthetic mixtures: Runnalls' algorithm, denoted RU, Algorithm~\ref{alg:hkl}, denoted NN, and the clustering method of \citet{goldberger2005hierarchical}, denoted GR. GR is fast but does not minimize \eqref{eq:U}, so it serves as a reference for both cost and accuracy. Their settings are the same in all experiments. NN uses $L=\ExOneL$ and $S=K$, so that its second phase runs only if $E$ becomes empty, and GR starts from the $K$ components of largest weight and stops when the assignment repeats or after \ExOneMaxIter ~iterations. RU and NN share the implementation of the merge and of the cost \eqref{eq:runnalls-cost}. Times are measured using an AMD Ryzen 9 5900HX, 32 GB of RAM, Windows 11, and MATLAB R2026a.

The experiments differ in the kind of mixture, the number of components $N$, the dimension $d$ and the target order $K$. We consider two kinds of mixtures. In the first kind, called clusters, the means are drawn around $\max(2,\mathrm{round}(N/12))$ random centers with unit spread, the covariances have the form $AA^{\top}+0.3I$ for a random $A$, and the weights are positive and normalized, which reflects the grouped structure that arises in filtering. The second kind, called products, is the product of a forward and a backward mixture with $\mathrm{round}(\sqrt{N})$ components each, as in two-filter smoothing. The means of both factors lie around two common centers, and every weight of the product contains the likelihood $\mathcal{N}(m_i;m_j',P_i+P_j')$ of its pair, so the weights span many orders of magnitude. We sweep $N\in\{500,1000,2000,5000,10000\}$, $d\in\{2,3,5\}$ and $K\in\{N/5,N/20,N/50\}$, the last two being typical of Gaussian sum smoothing, and repeat every configuration over \ExOneMC{} Monte Carlo runs.

The quantities that we compare test the results in Section~\ref{sec:theory} and the accuracy of the output: (i) the computation time of each method; (ii) the evaluation ratio, that is, the number of cost evaluations \eqref{eq:runnalls-cost} of RU divided by that of NN; (iii) the fraction of runs in which NN returns the partition of RU, which Proposition~\ref{prop:exact} characterizes; (iv) the bound \eqref{eq:U} of NN and of GR divided by that of RU; and (v) the normalized integral squared difference \citep{schieferdecker2009} between each reduced mixture $q$ and the original mixture $p$,
\begin{equation}\label{eq:isd}
    \mathrm{NISD}(p,q) := \frac{\int_{\mathbb{R}^d}\big(p(x)-q(x)\big)^2\textnormal{d}x}{\int_{\mathbb{R}^d}\big(p(x)^2+q(x)^2\big)\textnormal{d}x},
\end{equation}
which, unlike the KL divergence, has a closed form for Gaussian mixtures, and which does not depend on the criterion that each method optimizes.

\begin{figure*}[t]
    \centering
    \includegraphics[width=\textwidth]{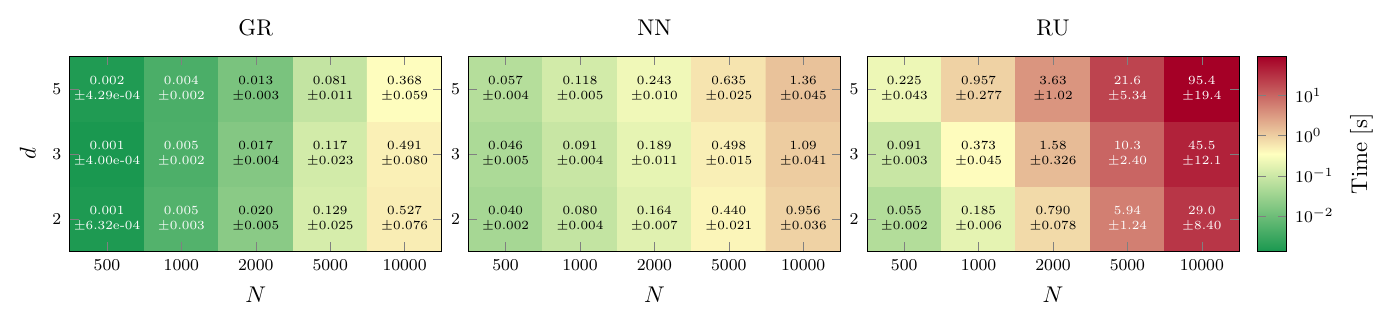}
    \vspace{-8mm}
    \caption{Computation time in seconds of GR, NN and RU on the $(N,d)$ grid for clusters with $K=N/\ExOneKfig$, mean and standard deviation over \ExOneMC{} Monte Carlo runs.}
    \label{fig:Example1Heatmaps}
\end{figure*}
\begin{table}[t]
    \centering
    \caption{Comparison with RU. Evaluation and time ratios at $N=\ExOneNmax$; exact partitions and bounds \eqref{eq:U} relative to RU over all $N$. Means over $d$.}\label{tab:Example1}
    \resizebox{\columnwidth}{!}{\begin{tabular}{llccccc}
\hline
Mixture & $K$ & Evaluations & Time & Exact & $U_{\mathrm{NN}}/$ & $U_{\mathrm{GR}}/$ \\
 & & RU/NN & RU/NN & NN & $U_{\mathrm{RU}}$ & $U_{\mathrm{RU}}$ \\
\hline
Clusters & $N/5$ & 392 & 50.9 & 37\% & 1.000 & 1.172 \\
 & $N/20$ & 379 & 47.6 & 16\% & 0.999 & 1.178 \\
 & $N/50$ & 376 & 47.3 & 5\% & 1.000 & 1.100 \\
Product & $N/5$ & 365 & 183.8 & 0\% & 1.046 & 1.384 \\
 & $N/20$ & 341 & 164.7 & 0\% & 1.041 & 1.185 \\
 & $N/50$ & 337 & 161.5 & 0\% & 1.036 & 1.104 \\
\hline
\end{tabular}}
\end{table}
Figure~\ref{fig:Example1Heatmaps} shows the computation times on clusters. The time of RU grows quadratically with $N$ and reaches \ExOneTimeRUmax{} seconds at $N=\ExOneNmax$, while NN needs at most \ExOneTimeNNmax{} seconds in that column. At $N=500$, NN is up to \ExOneSpeedNNsmallMax{} times faster than RU. At $N=\ExOneNmax$, it is between \ExOneSpeedNNminHigh{} and \ExOneSpeedNNmax{} times faster, and its advantage roughly doubles from $N=5000$ to $N=\ExOneNmax$, which is the linear growth that Proposition~\ref{prop:cost} predicts. GR, in contrast, becomes faster as $d$ grows. The centers of the clusters are drawn with a fixed spread, so the groups overlap less in higher dimension and the assignment of GR stops changing after fewer iterations.

Table~\ref{tab:Example1} explains the acceleration by the evaluation ratio. With $S=K$, the second phase of Algorithm~\ref{alg:hkl} runs only if $E$ empties before $K$ components remain, so the term $S^2-\frac12K^2$ of \eqref{eq:speedup}, which counts the cost table of a second phase on $S$ components, drops out and $\sigma=(N^2-\frac12K^2)/((2N-K)L)$. At $N=\ExOneNmax$, the prediction $\sigma$ lies between \ExOneSigmaMin{} and \ExOneSigmaMax{}, and the measured evaluation ratio between \ExOneEvalMinHigh{} and \ExOneEvalMaxHigh{}. It is larger than predicted because $E$ stores mutual neighbors once and merged components often keep fewer than $L$ candidates, so the count $(2N-S)L$ of Proposition~\ref{prop:cost} is not attained. The ratio of computation times is smaller than the evaluation ratio, because NN also searches for neighbors and maintains its candidates, which Proposition~\ref{prop:cost} does not count.

By skipping pairs, NN may also merge differently from RU. NN returns the partition of RU in \ExOneExactSmallHigh{}\% of the runs on clusters with $N=500$, in \ExOneExactClustersHigh{}\% over all runs on clusters, and in \ExOneExactProductHigh{}\% of the runs on products. Agreement becomes rare as $N$ grows because, by Proposition~\ref{prop:exact}, every merge of RU in the first phase must join a candidate pair, and the number of merges grows with $N$. However, a different partition need not give a different bound. For clusters the bound \eqref{eq:U} of NN stays within \ExOneUHighMax{}\% of that of RU in every cell, and it is often slightly smaller, which is possible since both algorithms are greedy, as discussed after Proposition~\ref{prop:cert}. GR does not minimize \eqref{eq:U}, and its bound exceeds that of RU by \ExOneUGRminHigh{}\% to \ExOneUGRmaxHigh{}\% over clusters and products.

The discussion after Corollary~\ref{cor:groups} identifies components of small weight as the main source of differences between NN and RU, and the products confirm it. Most of their components have negligible weight, and RU merges such a component with a distant one at almost no cost, a pair that the Euclidean nearest neighbors miss. The bound of NN exceeds that of RU by \ExOneUProductHighMean{}\% on average and by at most \ExOneUProductHighMax{}\% in the worst cell. In exchange, NN runs between \ExOneSpeedNNproductMin{} and \ExOneSpeedNNproductMax{} times faster than RU on products at $N=\ExOneNmax$, while on clusters it is at least \ExOneSpeedNNallMin{} times faster for every $K$.
\begin{figure*}[t]
    \centering
    \vspace{-0.3cm}
    \includegraphics[width=1\textwidth]{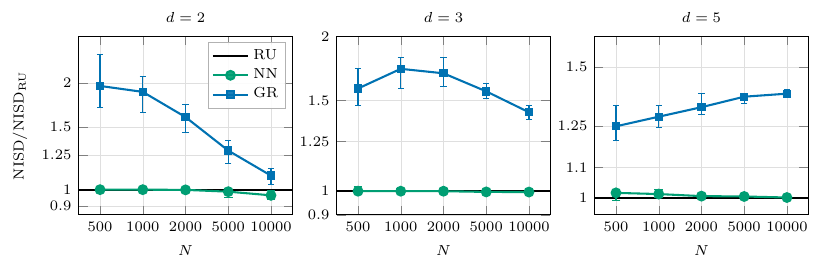}
    \vspace{-8mm}
    \caption{NISD of NN and GR divided by that of RU, the horizontal line at one, as a function of $N$, for clusters with $K=N/\ExOneKfig$. The ratio is taken run by run, and the markers and bars show its median and interquartile range over \ExOneMC{} Monte Carlo runs. Values below one favor the method over RU.}
    \label{fig:Example1RatioNISD}
\end{figure*}
The absolute NISD hides the differences between methods. For $d=2$ the median NISD of RU falls from $\ExOneNisdRUTwoFirst$ at $N=500$ to $\ExOneNisdRUTwoLast$ at $N=\ExOneNmax$, since $K$ grows with $N$ and the components overlap more, whereas for $d=5$ it is still \ExOneNisdRUHighLast{} at $N=\ExOneNmax$. Figure~\ref{fig:Example1RatioNISD} therefore divides the NISD of each run by that of RU on the same mixture. The median of NN stays within \ExOneNisdHighMax{}\% of RU in every cell. GR lies above RU in every cell of the figure, between \ExOneNisdGRminHigh{} and \ExOneNisdGRmaxHigh{} times its NISD.

\section{Conclusions}\label{sec:conclusions}
This paper accelerated Runnalls' KL reduction of Gaussian mixtures by restricting its merges to pairs of nearest neighbors and completing the reduction with the unrestricted algorithm once few components remain. For any reduction by merges, the sum of the merge costs bounds the KL divergence between the original and the reduced mixture, and both algorithms minimize this bound greedily, the proposed one over fewer pairs. The proposed algorithm performs the same merges as Runnalls' algorithm if and only if the latter merges only candidate pairs while the restriction is active, which holds when the components form groups that the neighbors cover and that lie far apart relative to their spread and their weights. Its number of cost evaluations grows only linearly with the number of components. In the experiments, it was one to two orders of magnitude faster than Runnalls' algorithm on large mixtures, with almost the same bound when the components form groups and a slightly larger one on products of forward and backward mixtures. Since components of small weight are the main source of differences, future work includes candidate sets that account for the covariances and weights of the components.
\vspace{-0.2cm}
\balance
\bibliography{bibliography}

\begin{thebibliography}{20}
\providecommand{\natexlab}[1]{#1}
\providecommand{\url}[1]{\texttt{#1}}
\providecommand{\urlprefix}{URL }
\expandafter\ifx\csname urlstyle\endcsname\relax
  \providecommand{\doi}[1]{doi:\discretionary{}{}{}#1}\else
  \providecommand{\doi}{doi:\discretionary{}{}{}\begingroup
  \urlstyle{rm}\Url}\fi

\bibitem[{Balenzuela et~al.(2022)Balenzuela, Wills, Renton, and
  Ninness}]{balenzuela2022parameter}
Balenzuela, M.P., Wills, A.G., Renton, C., and Ninness, B. (2022).
\newblock Parameter estimation for jump markov linear systems.
\newblock \emph{Automatica}, 135, \textnormal{Art.} 109949.

\bibitem[{Cede{\~n}o et~al.(2023)Cede{\~n}o, Gonz{\'a}lez, Godoy, Carvajal, and
  Ag{\"u}ero}]{cedeno2023mathematics}
Cede{\~n}o, A.L., Gonz{\'a}lez, R.A., Godoy, B.I., Carvajal, R., and
  Ag{\"u}ero, J.C. (2023).
\newblock On filtering and smoothing algorithms for linear state-space models
  having quantized output data.
\newblock \emph{Mathematics}, 11(6), 1327.

\bibitem[{Cede{\~n}o et~al.(2025)Cede{\~n}o, Gonz{\'a}lez, and
  Ag{\"u}ero}]{cedeno2025quadrature}
Cede{\~n}o, A.L., Gonz{\'a}lez, R.A., and Ag{\"u}ero, J.C. (2025).
\newblock The quadrature {G}aussian sum filter and smoother for {W}iener
  systems.
\newblock arXiv:2505.08469.

\bibitem[{Cover and Thomas(2006)}]{cover2006}
Cover, T.M. and Thomas, J.A. (2006).
\newblock \emph{Elements of Information Theory}.
\newblock Wiley-Interscience, Hoboken, NJ, 2nd edition.

\bibitem[{Crouse et~al.(2011)Crouse, Willett, Pattipati, and
  Svensson}]{crouse2011look}
Crouse, D.F., Willett, P., Pattipati, K., and Svensson, L. (2011).
\newblock A look at {G}aussian mixture reduction algorithms.
\newblock In \emph{Proceedings of the 14th International Conference on
  Information Fusion}. Chicago, IL, USA.

\bibitem[{Fr{\"a}nti et~al.(2006)Fr{\"a}nti, Virmajoki, and
  Hautam{\"a}ki}]{franti2006fast}
Fr{\"a}nti, P., Virmajoki, O., and Hautam{\"a}ki, V. (2006).
\newblock Fast agglomerative clustering using a $k$-nearest neighbor graph.
\newblock \emph{IEEE Transactions on Pattern Analysis and Machine
  Intelligence}, 28(11), 1875--1881.

\bibitem[{Friedman et~al.(1977)Friedman, Bentley, and
  Finkel}]{friedman1977algorithm}
Friedman, J.H., Bentley, J.L., and Finkel, R.A. (1977).
\newblock An algorithm for finding best matches in logarithmic expected time.
\newblock \emph{ACM Transactions on Mathematical Software}, 3(3), 209--226.

\bibitem[{Goldberger and Roweis(2005)}]{goldberger2005hierarchical}
Goldberger, J. and Roweis, S.T. (2005).
\newblock Hierarchical clustering of a mixture model.
\newblock In \emph{Advances in Neural Information Processing Systems 17 (NIPS
  2004)}, 505--512. MIT Press.

\bibitem[{Gonz{\'a}lez and Cede{\~n}o(2025)}]{gonzalez2025simultaneous}
Gonz{\'a}lez, R.A. and Cede{\~n}o, A.L. (2025).
\newblock Simultaneous input and state estimation under output quantization: {A
  Gaussian} mixture approach.
\newblock \emph{IEEE Control Systems Letters}, 9, 1946--1951.

\bibitem[{Hershey and Olsen(2007)}]{hershey2007}
Hershey, J.R. and Olsen, P.A. (2007).
\newblock Approximating the {K}ullback-{L}eibler divergence between {G}aussian
  mixture models.
\newblock In \emph{Proceedings of the IEEE International Conference on
  Acoustics, Speech and Signal Processing (ICASSP)}, volume~4, 317--320.

\bibitem[{Runnalls(2007)}]{runnalls2007}
Runnalls, A.R. (2007).
\newblock {Kullback-Leibler} approach to {G}aussian mixture reduction.
\newblock \emph{IEEE Transactions on Aerospace and Electronic Systems}, 43(3),
  989--999.

\bibitem[{Salmond(1990)}]{salmond1990}
Salmond, D.J. (1990).
\newblock Mixture reduction algorithms for target tracking in clutter.
\newblock In \emph{Signal and Data Processing of Small Targets 1990, Proc.
  SPIE}, volume 1305, 434--445.

\bibitem[{Schieferdecker and Huber(2009)}]{schieferdecker2009}
Schieferdecker, D. and Huber, M.F. (2009).
\newblock Gaussian mixture reduction via clustering.
\newblock In \emph{Proceedings of the 12th International Conference on
  Information Fusion}, 1536--1543.

\bibitem[{Sorenson and Alspach(1971)}]{sorenson1971}
Sorenson, H.W. and Alspach, D.L. (1971).
\newblock Recursive {B}ayesian estimation using {G}aussian sums.
\newblock \emph{Automatica}, 7(4), 465--479.

\bibitem[{Terejanu et~al.(2008)Terejanu, Singla, Singh, and
  Scott}]{terejanu2008}
Terejanu, G., Singla, P., Singh, T., and Scott, P.D. (2008).
\newblock Uncertainty propagation for nonlinear dynamic systems using
  {G}aussian mixture models.
\newblock \emph{Journal of Guidance, Control, and Dynamics}, 31(6), 1623--1633.

\bibitem[{Vo and Ma(2006)}]{voma2006}
Vo, B.N. and Ma, W.K. (2006).
\newblock The {G}aussian mixture probability hypothesis density filter.
\newblock \emph{IEEE Transactions on Signal Processing}, 54(11), 4091--4104.

\bibitem[{Wang et~al.(2026)Wang, Li, Zeng, Meng, and
  Zhang}]{gaussianherding2025}
Wang, T., Li, M., Zeng, G., Meng, C., and Zhang, Q. (2026).
\newblock Gaussian herding across pens: An optimal transport perspective on
  global gaussian reduction for 3dgs.
\newblock \emph{Advances in Neural Information Processing Systems}, 38,
  157898--157923.

\bibitem[{West(1993)}]{west1993}
West, M. (1993).
\newblock Approximating posterior distributions by mixtures.
\newblock \emph{Journal of the Royal Statistical Society. Series B
  (Methodological)}, 55(2), 409--422.

\bibitem[{Williams and Maybeck(2003)}]{williams2003}
Williams, J.L. and Maybeck, P.S. (2003).
\newblock Cost-function-based {G}aussian mixture reduction for target tracking.
\newblock In \emph{Proceedings of the 6th International Conference on
  Information Fusion}, 1047--1054.

\bibitem[{Zhang et~al.(2024)Zhang, Zhang, and Chen}]{zhang2024gaussian}
Zhang, Q., Zhang, A.G., and Chen, J. (2024).
\newblock Gaussian mixture reduction with composite transportation divergence.
\newblock \emph{IEEE Transactions on Information Theory}, 70(7), 5191--5212.

\end{thebibliography}
\end{document}